%% file: main-01.tex
\documentclass[10pt,conference,letterpaper]{IEEEtran}
\IEEEoverridecommandlockouts

\usepackage{amsmath,amssymb,amsfonts}
\usepackage{algorithm}
\usepackage{algorithmicx}
\usepackage{algpseudocode}
\usepackage{bm}
\usepackage{graphicx}
\usepackage{textcomp}
\usepackage{xcolor}
\usepackage{tikz}
\usetikzlibrary{arrows.meta,calc,fit,decorations.pathreplacing,decorations.pathmorphing}
\usepackage{float}
\usepackage{subcaption}
\usepackage[T1]{fontenc}
\usepackage{verbatim}
\usepackage{hyperref}
\usepackage{makecell}
\usepackage{booktabs}
\usepackage{array} 
\usepackage{amsthm}
\usepackage{graphbox} 
\usepackage{adjustbox}
\usepackage{balance}
\usepackage{multirow}
\usepackage[capitalize]{cleveref}
\usepackage{footnote}
\usepackage{threeparttable}
\usepackage{caption}
\usepackage{lipsum}
\usepackage{physics}
\usepackage{braket}
\usepackage{stfloats}
\usepackage[section]{placeins}
\def\BibTeX{{\rm B\kern-.05em{\sc i\kern-.025em b}\kern-.08em
    T\kern-.1667em\lower.7ex\hbox{E}\kern-.125emX}}

\newtheorem{prop}{Proposition}

\theoremstyle{remark}

\theoremstyle{definition}

\newcommand{\eqdef}{\stackrel{\triangle}{=}}

\crefname{section}{Sec.}{Secs.}

\begin{document}

\title{Spatial Superposition as a Forwarding Primitive\\ for Entanglement Routing
}

\author{Claudio Pellitteri, Adam Pearson, Francesco Mazza,~\IEEEmembership{Graduate~Student~Member,~IEEE}, Rajiuddin Sk,\\ Marcello~Caleffi,~\IEEEmembership{Senior~Member,~IEEE}, Angela~Sara~Cacciapuoti,~\IEEEmembership{Senior~Member,~IEEE}\thanks{The authors are with the \href{www.quantuminternet.it}{www.QuantumInternet.it} research group, University of Naples Federico II, Naples, 80125 Italy.}
    \thanks{This work has been funded by the European Union under Horizon Europe ERC-CoG grant QNattyNet, n.101169850. 
    Views and opinions expressed are however those of the author(s) only and do not necessarily reflect those of the European Union or the European Research Council Executive Agency. Neither the European Union nor the granting authority can be held responsible for them.}}

\maketitle

\begin{abstract}
 Entanglement routing separates route selection, a control-plane task, from forwarding, the data-plane realization of the selected route. Conventional repeater-based forwarding provisions elementary entanglement on selected links and relies on repeater operations. This mode requires the selected route to be supported by operational capabilities for elementary-entanglement provisioning and entanglement-connection operations, which may be limiting in heterogeneous or capability-constrained quantum networks. This paper introduces spatial-superposition forwarding as a flexible data-plane primitive for implementing selected routes under such constraints. Rather than relying on homogeneous repeater capabilities at every forwarding stage, the proposed primitive uses coherent propagation through spatially superposed links, making the route itself part of the forwarding semantics. For correlated depolarizing channels, used as a quantum analogue of classical burst-error models, we analytically prove that the Bell-state fidelity of the routed entangled resource converges to unity with the number of forwarding stages at every non-zero noise level, including the zero-quantum-capacity point of the considered model. This shows that capability constraints along a route can be turned from blocking conditions into part of the forwarding mechanism itself. Simulations with the Q2NS quantum network simulator confirm rapid convergence of fidelity and concurrence, robustness to randomly heterogeneous channel parameters, and Bell-state identification from classical measurements. 
\end{abstract}


\section{Introduction}
\label{sec:01}
The Quantum Internet is a networked communication infrastructure built around quantum entanglement as its defining operational resource~\cite{Kimble2008, CacCal-26, rfc9340, Van-14,CacCalSte-19}. Distributed quantum computing, quantum-enhanced sensing, and information-theoretically secure communication, among others, all rely on the ability to create, distribute, and process entanglement across remote quantum nodes. 
This makes entanglement routing a fundamental network function. 

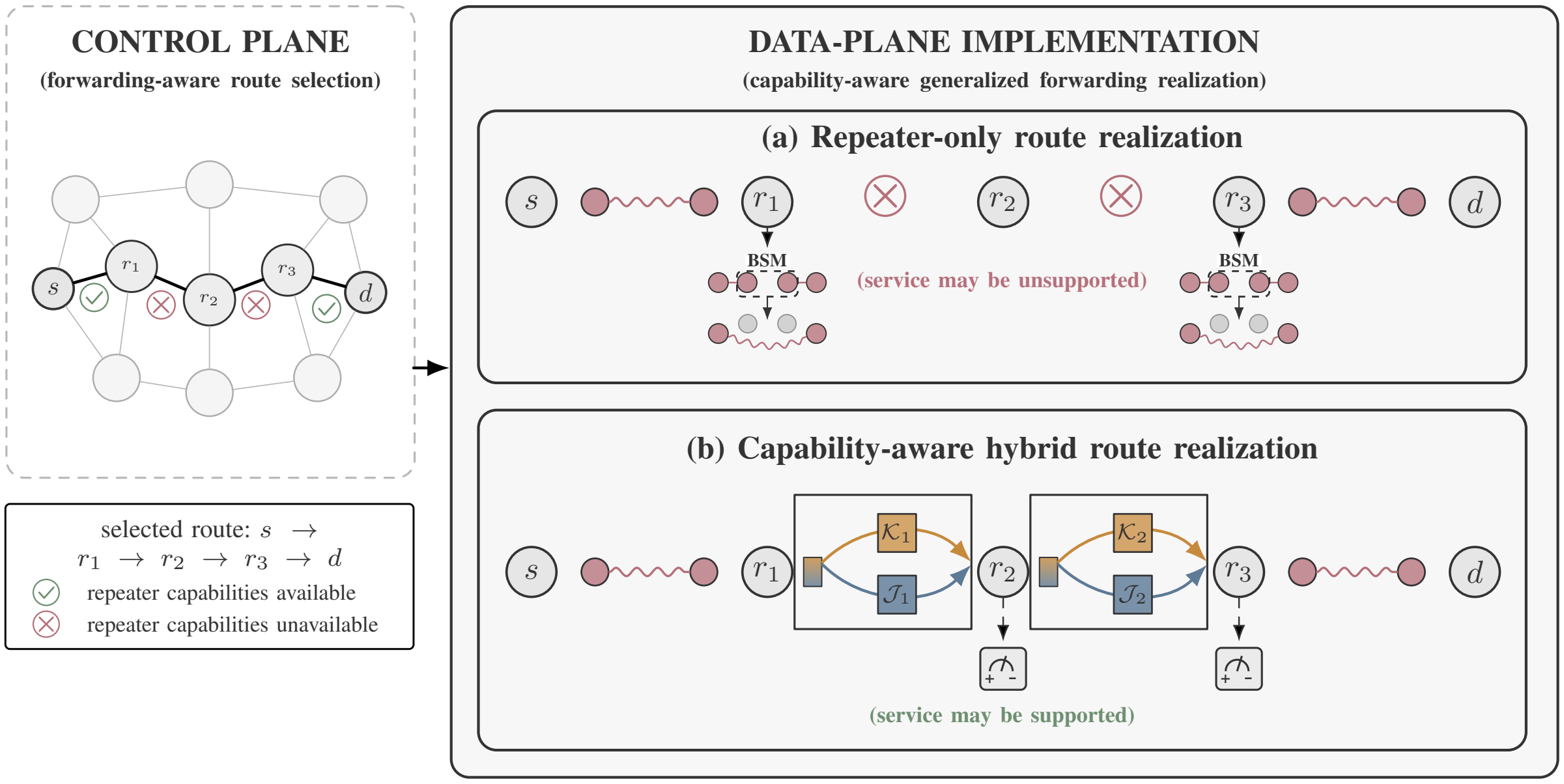
\begin{figure*}
    \centering
    \resizebox{0.98\textwidth}{!}{\input{figures/tikz/protocol_comparison}}
    \caption{\textbf{Capability-aware forwarding over a selected quantum route.} The control plane selects a route, while the data plane implements it through a forwarding mode compatible with the available operational capabilities. Repeater-based forwarding requires elementary-entanglement provisioning and entanglement-connection operations along the route; if these are missing, a topologically valid route may become operationally constrained. Spatial-superposition forwarding provides a complementary mode in which coherent propagation through superposed links makes the route itself part of the forwarding semantics.}
    \label{fig:01}
\end{figure*}

From a networking perspective, entanglement routing follows the standard separation between routing and forwarding, as summarized in~\cref{fig:01} and reviewed in~\cite{AbaBat-25}. Routing is the control-plane task of selecting a path according to network-state information, service requirements, and the adopted routing metric, whereas forwarding is the data-plane task that implements the selected route. As customary in the quantum-networking literature, the term forwarding is used by analogy with classical forwarding, but it does not reduce to classical match-and-forward processing. Rather, it denotes the data-plane operations that sustain, extend, manipulate, or consume entanglement along the selected route~\cite{AbaBat-25, CalCac-26, rfc, RFC_lopez}.

In entanglement-routing models, the forwarding phase is typically realized by provisioning elementary entanglement along selected links and then performing repeater operations, including swapping and purification~\cite{HumKalRay-18, PanBouZei-98, AzEcSo-23}. If suitable entanglement is already available, elementary generation can instead be skipped, and forwarding operates by manipulating, extending, or consuming the available resource. 

This repeater-based forwarding mode is fundamental, but it requires the selected route to be supported by operational capabilities for elementary-entanglement provisioning and entanglement-connection operations. Such a requirement may be limiting in heterogeneous or capability-constrained quantum networks, where not all candidate routes are backed by the same quantum-network infrastructure, or where different tiers with different hardware capabilities are interconnected~\cite{CalCac-26}. Moreover, additional hops typically introduce more opportunities for fidelity degradation. Hence, path length and link quality naturally become central factors in routing decisions.

A promising approach for complementing repeater-based forwarding under heterogeneous or capability-constrained regimes emerges from the quantization of the communication process at the level of propagation~\cite{ChiKri-19, CalSimCac-23, CalCac-20, AbbWecBra-20,ChiBanAli-21,EblSalChi-18,ChaShiDur-2025}. In this paradigm, a quantum particle is not constrained to traverse a single, well-defined communication link. Rather, it can propagate along distinct links in coherent superposition, so that the instantiation of the communication channels underlying the traversed links acquires a genuinely quantum character~\cite{ChiKri-19, PelCalCac-25,ChaShiDur-2025}. Building on this principle, it has recently been shown that a separable state propagating through a superposition of communication links deterministically emerges as an entangled state at the receiver, with the interference among the superposed links acting as the entangling mechanism. Remarkably, this holds even when the superposed links are noisy~\cite{SkPelCal-26, PelSkCal-26}. However, this mechanism has so far been analyzed within the elementary neighborhood of one node. It remains open whether the same principle can be composed across an extended network graph and whether it can define genuine multi-hop forwarding semantics.

In this work, we show that this principle can be lifted to the network level by defining new forwarding semantics that complement the repeater-based one. The goal is not to replace repeater-based forwarding, but to provide an alternative route implementation when elementary-entanglement provisioning or entanglement-connection operations are unavailable, limited, or not scheduled along parts of the selected route, as illustrated in Fig.~1(b). This perspective is particularly relevant for quantum networks in which advanced quantum operations are not uniformly available across the infrastructure. In a repeater-based model, a route may be topologically available but operationally unusable if the required provisioning or connection capabilities are not available along it. 

\textit{Spatial-superposition forwarding addresses precisely this regime by making propagation itself part of the data-plane forwarding operations}. Specifically, the selected route is implemented through a spatial-superposition forwarding primitive, whereby the routed quantum state is coherently propagated, hop after hop, through spatially superposed communication links. Under these semantics, a path is therefore not merely a sequence of links on which elementary entanglement is created and later processed through repeater operations, but a sequence of coherent forwarding stages whose interference effects shape the final routed entangled resource. In this sense, the route itself becomes part of the forwarding semantics. The resulting framework should be interpreted as a general route-mediated forwarding process. It is agnostic with respect to how the routed entangled resource is placed and subsequently stored, transformed, or consumed by subsequent network operations. Secs.~\ref{sec:03} and~\ref{sec:05} discuss this aspect in more detail.

Crucially, for correlated depolarizing channels, used here as a quantum noise model analogous to classical burst-error channels, we analytically prove that the selected route can deliver an entangled resource whose Bell-state fidelity converges to unity with the number of forwarding stages at every non-zero noise level, including the zero-quantum-capacity point of the considered model. This shows that, under the considered model, capability constraints along a route can be turned from blocking conditions into part of the forwarding mechanism itself. Equivalently, forwarding stages that would conventionally represent additional degradation can instead refine the generated entangled resource.

The main contributions can be summarized as follows.
\begin{itemize}
    \item We introduce a spatial-superposition forwarding model as a flexible data-plane primitive for implementing selected routes when conventional repeater-based forwarding is constrained by missing, limited, or unavailable elementary-entanglement provisioning or entanglement-connection operations. The primitive extends the forwarding toolbox by making routes operationally useful under heterogeneous or capability-constrained conditions.
    \item We analytically characterize the entangled resource routed through a sequence of spatial-superposition forwarding stages, highlighting the roles of the number of stages, the channel noise, and the control-measurement outcomes.
    \item We numerically validate the proposed forwarding primitive using the Q2NS network simulator~\cite{PeaMazCal-26a}, showing rapid convergence of fidelity and concurrence to unity, robustness to randomly heterogeneous channel parameters, and Bell-state identification from the classical control-measurement record.
    \item We discuss how the proposed primitive opens the way to service-adaptive, forwarding-aware routing, where route selection accounts not only for physical-link attributes, but also for how the selected forwarding mode generates, refines, or manipulates entangled resources for subsequent network operations.
\end{itemize}
The remainder of the paper is organized as follows. In~\cref{sec:02}, the spatial superposition formalism is briefly introduced. The main theoretical results concerning the proposed spatial-superposition forwarding primitive are presented in~\cref{sec:03}. In~\cref{sec:04}, the simulated results obtained using Q2NS are shown and compared with the theoretical predictions. In~\cref{sec:05}, an overview of the implications of our findings and an outline of several future research directions opened by this work are presented.

\section{Spatial-Superposition Formalism}
\label{sec:02}
A quantum particle is not necessarily constrained to propagate through a single communication link. Instead, its propagation process can itself exhibit quantum coherence, allowing the particle to evolve through a coherent superposition of spatially distinct communication links. In this framework, the communication link is regarded as the physical propagation branch, while each link is associated with an underlying quantum channel describing the evolution experienced by the quantum state during transmission. As a consequence, quantum coherence is lifted to the propagation process itself, making the communication route part of the quantum evolution. This paradigm has been theoretically formalized in~\cite{ChiKri-19} and experimentally demonstrated in different physical setups, including interferometric implementations, where a photon is coherently delocalized over distinct spatial modes before recombination~\cite{PanLupAep-23,ChaKarTS-25,BhaChaMah-26,RubRozChi-21}. We briefly summarize the formalism below.

Consider two quantum channels $\mathcal{K}(\cdot)$ and $\mathcal{J}(\cdot)$, each associated with a distinct link and acting on a target state $\rho$. The choice of the branch is coherently controlled by an ancillary system prepared in $\rho_c$, so that the effective transformation is a coherent superposition of channel uses. The resulting joint evolution is:
\begin{equation}
\label{eq:01}
\mathcal{S}(\mathcal{K},\mathcal{J})(\rho)=\sum_{ij}S_{ij}\,(\rho\otimes\rho_c)\,S^\dagger_{ij},
\end{equation}
with the extended Kraus operators $S_{ij}$ given by
\begin{equation}
\label{eq:02}
S_{ij}=\beta_j\, K_i \otimes \ket{0_c}\bra{0_c} +\alpha_i\, J_j\otimes \ket{1_c}\bra{1_c}.
\end{equation}
Here $\{K_i\}$ and $\{J_j\}$ are the Kraus operators of $\mathcal{K}(\cdot)$ and $\mathcal{J}(\cdot)$, and $\{\alpha_i\}$, $\{\beta_j\}$ are the associated vacuum amplitudes -- describing, respectively, the evolution of the vacuum on the $\mathcal{K}$-branch while the particle propagates through the $\mathcal{J}$-branch, and vice versa. Normalization requires $\sum_i |\alpha_i|^2=1$ and $\sum_j |\beta_j|^2=1$ \cite{ChiKri-19}. The vacuum amplitudes are design parameters of the spatial-superposition operation. They determine the relative weights and phases associated with the coherently superposed links, and therefore control how the interference terms between the corresponding channel uses contribute to the effective output state. As such, these amplitudes are not only formal coefficients of the channel representation: they correspond to physical degrees of freedom that can be accessed in coherent path-superposition implementations \cite{ChiKri-19}. In interferometric implementations, for example, these degrees of freedom can be engineered through beam-splitter transmissivities, relative phase shifts, and other spatial-mode-dependent transformations \cite{PanLupAep-23}. This physical controllability motivates treating them as optimization variables. In the elementary setting in~\cite{PelSkCal-26}, precisely this design perspective was used to optimize the vacuum amplitudes according to a target channel-noise parameter. 


\section{Spatial-Superposition Forwarding Over a Selected Route}
\label{sec:03}
In this section, we characterize the spatial-superposition forwarding primitive introduced in Sec.~\ref{sec:01}. We consider a route already selected by the control plane and model its data-plane implementation as a sequence of forwarding stages, each corresponding to one application of the spatial-superposition map followed by a local control measurement and re-initialization. Specifically, at each stage, the routed quantum state propagates through a coherent superposition of two communication channels, after which the control qubit is locally measured and re-initialized before the next stage. This yields an iterative forwarding map whose output depends on the number of stages, on the channel parameters, and on the classical record of control-measurement outcomes.

\subsection{Forwarding-Stage Composition}
\label{sec:3.1}
We first derive the elementary update induced by one spatial-superposition forwarding stage and then show how consecutive stages compose along the selected route. Consider a routed two-qubit state $\rho$ entering a forwarding stage. The stage is implemented as a coherent superposition of channels $\mathcal{K}(\cdot)$ and $\mathcal{J}(\cdot)$, with Kraus operators $\{K_i\}$ and $\{J_j\}$ respectively, controlled by a  control qubit initialized in  $\rho_c=\ket{+}\bra{+}$. The joint state evolves as in~\eqref{eq:01}:
\begin{align}
\label{eq:03}
    &\mathcal{S}(\rho\otimes\rho_c)=\sum_{ij}S_{ij}(\rho\otimes\rho_c) S^\dagger_{ij}=\nonumber\\
    &=\sum_{ij}(\beta_j K_i\ket{0}\bra{0}+\alpha_i J_j\ket{1}\bra{1})\rho\otimes\rho_c (\beta^*_j K^\dagger_i\ket{0}\bra{0}+\nonumber\\
    &+\alpha^*_i J^\dagger_j\ket{1}\bra{1}),
\end{align}
where $\{\beta_j\}$ and $\{\alpha_i\}$ are the vacuum amplitudes relative to the two channels, satisfying the normalization condition $\sum_j|\beta_j|^2=1$ and $\sum_i|\alpha_i|^2=1$. At the receiving side of the forwarding stage, the control qubit is measured in the $X$-basis. Conditioned on the outcome $\ket{\pm}\bra{\pm}$, the routed two-qubit state is updated as:
\begin{equation}
\label{eq:04}
    \rho'_{\pm}=\mathcal{C}(\mathcal{K}(\rho)+\mathcal{J}(\rho)\pm\sum_{ij}\beta_j\alpha^*_i K_i\rho J^\dagger_j\pm\sum_{ij}\beta^*_j\alpha_i J_j\rho K^\dagger_i),
\end{equation}
where $\mathcal{C}=1/Tr[\mathcal{K}(\rho)+\mathcal{J}(\rho)\pm\sum_{ij}\beta_j\alpha^*_i K_i\rho J^\dagger_j\pm\sum_{ij}\beta^*_j\alpha_i J_j\rho K^\dagger_i]$ is a normalization constant and the $\pm$ sign is determined by the control-qubit measurement outcome.

To implement the next forwarding stage, the control qubit is re-initialized in $\ket{+}\bra{+}$, while the updated routed state is forwarded through a new superposition of channels $\mathcal{L}(\cdot)$ and $\mathcal{M}(\cdot)$, with Kraus operators $\{L_i\}$ and $\{M_i\}$, respectively. Conditioned again on the control qubit outcome $\ket{\pm}\bra{\pm}$, the updated routed state is: 
\begin{equation}
\label{eq:05}
    \rho_\pm''=\mathcal{C}'(\mathcal{L}(\rho')+\mathcal{M}(\rho')\pm\sum_{ij}\mu_j\lambda^*_i L_i\rho' M^\dagger_j\pm\sum_{ij}\mu^*_j\lambda_i M_j\rho' L^\dagger_i),
\end{equation}
with $\mathcal{C}'=1/Tr[\mathcal{L}(\rho')+\mathcal{M}(\rho')\pm\sum_{ij}\mu_j\lambda^*_i L_i\rho' M^\dagger_j\pm\sum_{ij}\mu^*_j\lambda_i M_j\rho' L^\dagger_i]$, and vacuum amplitudes $\{\lambda_i\}$ and $\{\mu_i\}$.

\begin{figure*}[t]
    \centering
    \begin{subfigure}[t]{0.48\textwidth}
        \centering
        \vspace{0pt}
        \includegraphics[width=0.83\textwidth]{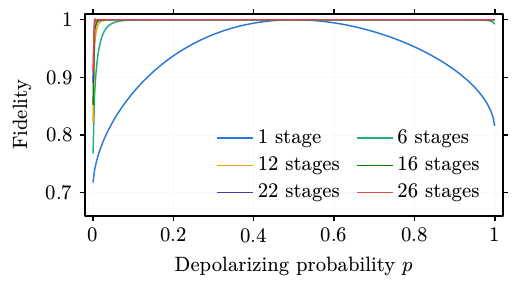}
        \caption{Fidelity vs $p$ for control qubits measured all in $\ket{+}\bra{+}$.}
        \label{fig:02_a}
    \end{subfigure} 
    \hfill
    \begin{subfigure}[t]{0.48\textwidth}
        \centering
        \vspace{0pt}
        \includegraphics[width=0.83\textwidth]{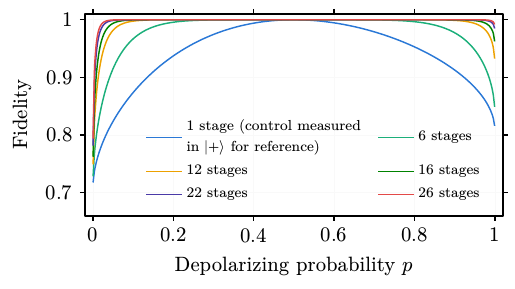}
        \caption{Fidelity vs $p$ for only half of control qubits measured in $\ket{+}\bra{+}$.}
        \label{fig:02_b}
    \end{subfigure}
    \caption{Bell-state fidelity as a function of the correlated-depolarizing parameter $p$ for different numbers of forwarding stages. Panels (a) and (b) refer to the all-plus and balanced control-measurement (where the first curve refers to the first stage measuring the control qubit in $\ket{+}\bra{+}$) records of Prop.~\ref{prop:1} and Prop.~\ref{prop:2}, respectively. The fidelity stays at $\frac{1}{\sqrt{2}}$ for $p=0$ and approaches unity for every $p\neq 0$ as the number of stages increases.}
    \label{fig:02}
\end{figure*}

\subsection{Multi-Stage Forwarding under Correlated Noise}
\label{sec:3.2}
We now analyze the repeated application of the forwarding-stage update over a selected route in the capability-constrained regime targeted by this paper. We consider route segments where elementary-entanglement provisioning is unavailable, limited, or not scheduled, so that forwarding cannot rely on pre-generated elementary entanglement and subsequent connection operations. The input is therefore an initially separable two-qubit routed state $\ket{00}\bra{00}$, which undergoes $n$ spatial-superposition forwarding stages.

As discussed in Sec.~\ref{sec:02}, the vacuum amplitudes are physical design parameters of the spatial-superposition operation, and they can be optimized according to the expected channel-noise regime. At the route level considered here, however, forwarding design introduces an additional degree of freedom: the number of spatial-superposition stages used to implement the selected route. This number is not only determined by the route topology, but also by the control-plane view of the operational capabilities available along the route. When some segments cannot support elementary-entanglement provisioning or entanglement-connection operations, spatial-superposition stages become part of the data-plane mechanism through which the selected route is implemented.

Therefore, the route-level forwarding problem is not only a vacuum-amplitude optimization problem. It may depend on the expected noise regime, on the number of available or required stages, and on the operational capabilities along the route. In this paper, we focus on a fixed-design instance of this broader problem: the vacuum amplitudes are selected once, according to a nominal design point, and then kept fixed across all forwarding stages. This means that the physical setup is not re-optimized at every stage as the actual channel parameter varies. Robustness is instead obtained from the composition of multiple forwarding stages along the selected route. This is what connects the primitive to service-adaptive, forwarding-aware routing: a route is evaluated not only through link attributes, but also through how its forwarding semantics generates, refines, or prepares the target entangled resource.

We focus on a correlated Pauli depolarizing model because it mirrors, in the quantum setting, the role of burst-error models in classical communication systems, where errors are not independent but occur in correlated clusters \cite{MacPal-02,FanHsiChe-18,VatRoyAna-99,YamNagShi-07}. This is a natural stress test for a forwarding process, since the routed quantum state is exposed to a sequence of channel uses along the selected route. For the analytical characterization, we consider the homogeneous setting in which the same correlated depolarizing parameter $p$ is used at every forwarding stage. This assumption enables the closed-form results below and is relaxed numerically in Sec.~\ref{sec:04}, where the correlated-depolarizing parameter is allowed to vary randomly across forwarding stages. Specifically, we assume that the channels superposed at each stage are instances of the correlated Pauli depolarizing map, defined as:
\begin{equation}
\label{eq:06}
    \mathcal{P}(\rho)=(1-p)\rho+\frac{p}{3}XX\rho XX+\frac{p}{3}YY\rho YY+\frac{p}{3}ZZ\rho ZZ.
\end{equation}
Under the parametrization in \eqref{eq:06}, the correlated-noise model includes a zero-quantum-capacity point at  $p=3/4$. Hence, it allows us to test the forwarding primitive in a strongly noisy regime that is meaningful from a networking perspective, rather than only as a mathematical corner case.
We now fix the vacuum amplitudes according to a nominal design point $p_0=1/2$. As aforementioned, these amplitudes are then kept fixed as the actual depolarizing-parameter $p$ varies and are not re-optimized at each forwarding stage. The following proposition shows that, for the all-plus control-measurement record, the multi-stage composition drives the routed state toward a maximally entangled state.

\begin{prop}
\label{prop:1}
Consider an initially separable two-qubit routed state $\ket{00}\bra{00}$ undergoing $n$ spatial-superposition forwarding stages over correlated depolarizing channels with actual parameter $p$. The vacuum amplitudes are fixed once, according to the nominal design point $p_0=1/2$, and are not re-optimized as the actual channel parameter $p$ varies. If the control-measurement outcome at every forwarding stage is $\ket{+}\bra{+}$, and the fixed vacuum amplitudes are
\begin{equation}
\label{eq:07}
    \alpha_0=-\beta_0=-\frac{1}{\sqrt{2}}, \,
    \alpha_1=-\alpha_2=-\alpha_3, \,
    \beta_1=-\beta_2=-\beta_3,
\end{equation}
with $\alpha_1=\beta_2=1/\sqrt{6}$, then, for large $n$, the routed state converges to
\begin{equation}
\label{eq:08}
    \rho=
    \begin{cases}
        \ket{00}\bra{00} & \text{for $p=0$}\\
        \ket{\Phi^+}\bra{\Phi^+} & \text{otherwise}.
    \end{cases}
\end{equation}
\end{prop}

\begin{proof}
\textit{Please refer to Appendix}~\ref{Appendix_A} 
\end{proof}

The result of Prop.~\ref{prop:1} is illustrated in~\cref{fig:02_a}, which reports the Bell-state fidelity as a function of the correlated-depolarizing parameter $p$ for different numbers of forwarding stages. Consistently with the proposition, the fidelity converges to unity as the number of stages increases.

Prop.~\ref{prop:1} considers the idealized all-plus control-measurement record. We now consider a second analytically tractable record in which the control outcomes are balanced: over the $n$ forwarding stages, the number of  $\ket{+}\bra{+}$ outcomes equals the number of $\ket{-}\bra{-}$ outcomes. This case is relevant because, with fixed vacuum amplitudes, the control-measurement record affects the finite-stage evolution and can influence both the convergence behavior and the final Bell state. The following proposition shows that the same asymptotic Bell-state convergence is obtained also for this balanced record.

\begin{prop}
\label{prop:2}
Consider an initially separable two-qubit routed state $\ket{00}\bra{00}$ undergoing $n$ spatial-superposition forwarding stages over correlated depolarizing channels with actual parameter $p$. The vacuum amplitudes are fixed once, according to the nominal design point $p_0=1/2$, and are not re-optimized as the actual channel parameter $p$ varies. If the control-measurement record contains equal numbers of $\ket{+}\bra{+}$ and $\ket{-}\bra{-}$ outcomes, and the fixed vacuum amplitudes are 
   \begin{equation}\label{eq:09}
    \alpha_0=-\beta_0=-\frac{1}{\sqrt{2}}, \,
    \alpha_1=-\alpha_2=-\alpha_3, \,
    \beta_1=-\beta_2=-\beta_3,
  \end{equation}
with $\alpha_1=\beta_2=1/\sqrt{6}$, then, for large $n$, the routed state converges to
\begin{equation}
\label{eq:10}
    \rho=
    \begin{cases}
        \ket{00}\bra{00} & \text{for $p=0$}\\
        \ket{\Phi^+}\bra{\Phi^+} & \text{otherwise}.
    \end{cases}
\end{equation}
\end{prop}

\begin{proof}
\textit{Please refer to Appendix}~\ref{Appendix_A} 
\end{proof}

The result of Prop.~\ref{prop:2} is illustrated in~\cref{fig:02_b}. As in the all-plus case, the Bell-state fidelity approaches unity as the number of forwarding stages increases for every $p\neq 0$. Hence, Props.~\ref{prop:1} and~\ref{prop:2} establish the fixed-design multi-stage behavior for two representative control-measurement records in the homogeneous correlated-noise setting. In particular, the vacuum amplitudes are optimized once for the nominal design point $p_0=1/2$, but the convergence persists as the actual homogeneous parameter $p$ varies, including at the zero-quantum-capacity point $p=3/4$ of the considered model.
More general operating conditions are investigated numerically in Sec.~\ref{sec:04}. There, we remove the analytical restrictions of a prescribed all-plus or balanced control record and also test randomly heterogeneous per-stage values of the correlated-depolarizing parameter. The simulations show that the same fixed vacuum-amplitude design remains effective beyond the homogeneous analytical setting and that the final Bell state can be inferred from the classical control-measurement record.

\paragraph{Generality of the forwarding framework} The analysis above considers a two-qubit routed state undergoing a sequence of spatial-superposition forwarding stages. This should be understood as the route-mediated transformation induced by the proposed primitive, rather than as a restriction to a single final service. Different network services can be obtained by choosing how the generated entangled resource is placed, stored, further forwarded, transformed, or consumed after one or more stages. Standard endpoint entanglement sharing can be pursued through a state-placement specialization. Once an entangled pair has been generated by a forwarding stage, one qubit may be retained at an upstream node, while the other is forwarded further along the selected route through spatial superpositions of single-qubit channels acting on the traveling half of the pair. Thus, distributing one half of an entangled pair to a downstream endpoint corresponds to a particular placement policy applied to the more general forwarding transformation characterized here. This is also why we refer to forwarding stages rather than only hops. In the route implementation analyzed above, each stage can be associated with one hop between consecutive nodes. More generally, a stage may represent a repeated use of the same segment, a loop-based refinement operation, or a spatial-superposition operation acting only on the traveling half of an entangled pair. The framework is therefore multi-stage by construction. Additional insights are provided in Sec.~\ref{sec:05}.
\section{Q2NS Evaluation of Spatial-Superposition Forwarding}
\label{sec:04}

Using Q2NS~\cite{PeaMazCal-26a}, an ns-3 based quantum network simulator, we evaluate the fixed-design multi-stage forwarding primitive beyond the analytical setting of Sec.~\ref{sec:03}. Specifically, we numerically investigate and extend the derived theoretical results in more operationally relevant conditions by addressing three main questions. First, we evaluate how the number of forwarding stages, viewed as a route-implementation degree of freedom available to the control plane, affects the routed state in the homogeneous setting given in Props.~\ref{prop:1} and~\ref{prop:2}, while relaxing any measurement-record assumptions. Second, we assess the robustness of the primitive when the per-link correlated-depolarizing parameter varies randomly and heterogeneously. Third, we examine how the final Bell frame, $\ket{\Phi^+}\bra{\Phi^+}$ versus $\ket{\Phi^-}\bra{\Phi^-}$, can be identified from the classical control-measurement record accumulated along the route.

It is important to note that the proposed primitive complements repeater-based forwarding rather than competing with it under the same operating assumptions. It provides an additional data-plane mode for route segments where elementary-entanglement provisioning or entanglement-connection operations are unavailable, limited, or not scheduled. In this regime, repeater-based forwarding may not be an admissible implementation for the affected segments, so the relevant question is not whether spatial-superposition forwarding outperforms repeaters, but how it behaves when repeater capabilities are constrained. Here, we focus on characterizing spatial-superposition forwarding in the capability-constrained regime targeted by this paper.

The Q2NS implementation constructs a linear chain of \texttt{QNode}s and a \texttt{QChannel} for each hop. Each \texttt{QChannel} applies a \texttt{QMap} that represents the two superposed physical links, waiting until the arrival of all \texttt{Qubit}s and then applying the spatial-superposition operator, $\mathcal{S}$, to their joint state. The receiving node's receive callback measures the control qubit in the X basis and records the result. If it is an intermediate node, then it resets the control qubit to $\ket{+}\bra{+}$ and sends the qubits to the next node. Otherwise, it finishes by recording the state's fidelities relative to $\ket{\Phi^+}\bra{\Phi^+}$ and $\ket{\Phi^-}\bra{\Phi^-}$ and concurrence. Thus, the combination of \texttt{QMap} and receive callback implements one stage of spatial-superposition forwarding. Below, we quantify results in terms of number of nodes, $m$, along the selected route, which corresponds to $n = m - 1$ spatial-superposition forwarding stages.

\begin{figure}[t]
    \centering
    \includegraphics[width=0.42\textwidth]{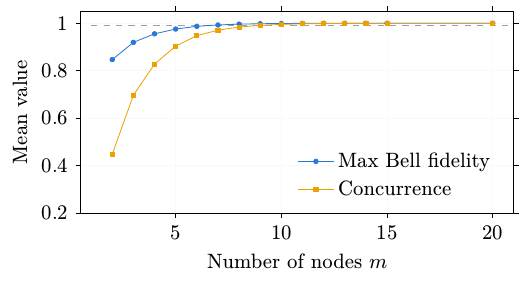}
    \caption{Convergence of fidelity and concurrence with number of nodes, $m$, along the selected route, for $p_0=1/2$-optimized vacuum amplitudes and homogeneous $p$ values. The fidelity is the maximum with either $\ket{\Phi^+}\bra{\Phi^+}$ or $\ket{\Phi^-}\bra{\Phi^-}$ since both can be generated when there is no measurement post-selection.}
    \label{fig:03}
\end{figure}


\begin{figure*}[t]
    \centering

    \begin{subfigure}[t]{0.48\textwidth}
        \includegraphics[width=0.88\textwidth]{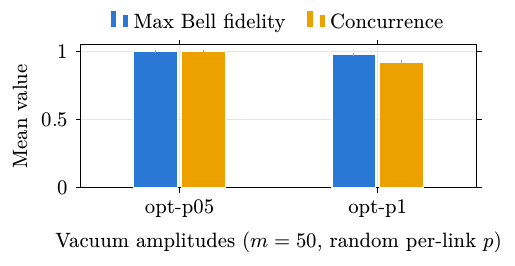}
        \caption{Mean fidelity and concurrence for $p_0=1/2$- and $p_0=1$-optimized vacuum amplitudes.}
        \label{fig:04_a}
    \end{subfigure}
    \hfill
    \begin{subfigure}[t]{0.48\textwidth}
        \centering
        \includegraphics[width=0.88\textwidth]{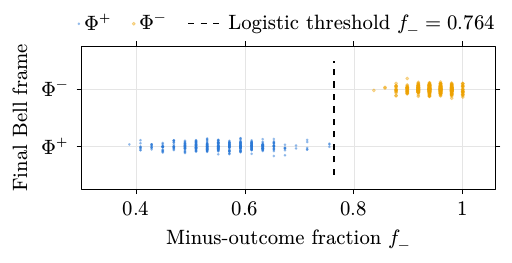}
        \caption{Separation of $\ket{\Phi^+}\bra{\Phi^+}$ and $\ket{\Phi^-}\bra{\Phi^-}$ with fraction of $\ket{-}\bra{-}$ control qubit measurements, $f_{-}$, for $p_0=1/2$-optimized vacuum amplitudes.}
        \label{fig:04_b}
    \end{subfigure}


    \caption{Statistics of the final state for randomly heterogeneous per-link correlated-depolarizing parameters at m=50.}
    \label{fig:04}
\end{figure*}

\begin{figure*}[t]
    \centering

    \begin{subfigure}[t]{0.48\textwidth}
        \centering
        \includegraphics[width=0.83\textwidth]{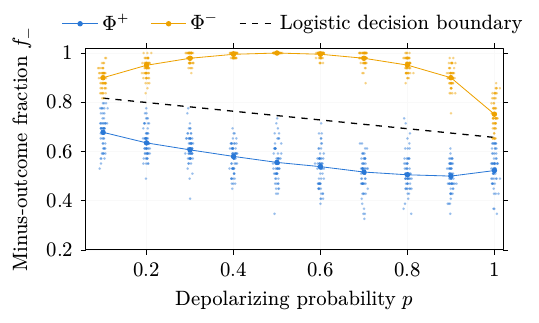}
        \caption{$p_0=1/2$-optimized vacuum amplitudes.}
        \label{fig:05_a}
    \end{subfigure}
    \hfill
    \begin{subfigure}[t]{0.48\textwidth}
        \centering
        \includegraphics[width=0.83\textwidth]{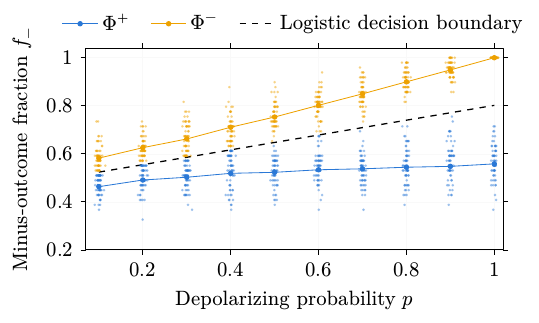}
        \caption{$p_0=1$-optimized vacuum amplitudes.}
        \label{fig:05_b}
    \end{subfigure}
    \caption{Separation of $\ket{\Phi^+}\bra{\Phi^+}$ and $\ket{\Phi^-}\bra{\Phi^-}$ with fraction of $\ket{-}\bra{-}$ control qubit measurements, $f_{-}$, for a sweep of homogeneous correlated-depolarizing parameters at m=50. This depends on the depolarizing probability and vacuum amplitudes.}
    \label{fig:05}
\end{figure*}

Fig.~\ref{fig:03} investigates the asymptotic behavior established by Props.~\ref{prop:1} and~\ref{prop:2}, while extending the evidence numerically to consider all measurement records without post-selection. In this case, forwarding can generate either $\ket{\Phi^+}\bra{\Phi^+}$ or $\ket{\Phi^-}\bra{\Phi^-}$. As such, we examine the maximum fidelity with both states, but identify how to distinguish the states later. The concurrence and fidelity converge to unity with an increasing number of nodes along the selected route, and therefore with an increasing number of forwarding stages. In this scenario, the qubits become maximally entangled around $m = 10$ and remain so for increasing values of $m$.


Fig.~\ref{fig:04_a} shows that the fixed-design behavior observed in Props.~\ref{prop:1} and~\ref{prop:2} extends numerically beyond the homogeneous analytical setting. We let the correlated-depolarizing parameter be independently drawn at each forwarding stage from a uniform distribution, while keeping the vacuum amplitudes fixed across the route. With the $p_0=1/2$-optimized amplitudes, the framework  consistently reaches near-maximal Bell fidelity and concurrence. We also test a different fixed design, optimized at $p_0=1$. This value is only the nominal design point for the vacuum amplitudes and does not correspond to a unitary channel, as follows from~\eqref{eq:06}. The $p_0=1$-optimized amplitudes still achieve a mean fidelity of $0.980$ and a mean concurrence of $0.924$. The stronger performance of the $p_0=1/2$ design may be due to the fact that the uniformly distributed per-stage parameters have a mean of $p=1/2$, but a full characterization is left to future work.

In general, the process can only generate $\ket{\Phi^+}\bra{\Phi^+}$ or $\ket{\Phi^-}\bra{\Phi^-}$, and never $\ket{\Psi^+}\bra{\Psi^+}$ or $\ket{\Psi^-}\bra{\Psi^-}$, since the noisy map will never generate any $\ket{01}$ or $\ket{10}$ terms, as shown in Appendix~\ref{Appendix_A}. However, if one cannot distinguish which of these two states has been generated, the entanglement is unusable. Our simulations suggest that the control-measurement record is the key to identifying these states and unlocking usable entanglement.


As can be seen in Fig.~\ref{fig:05}, there is a clear separation between $\ket{\Phi^+}\bra{\Phi^+}$ and $\ket{\Phi^-}\bra{\Phi^-}$ based on the fraction of $\ket{+}\bra{+}$ versus $\ket{-}\bra{-}$ control-qubit measurements accumulated along the route, which we measure as the fraction of $\ket{-}\bra{-}$ outcomes out of total outcomes, $f_{-}$. Specifically, the simulation results suggest a $p$-dependent empirical classification threshold for $f_{-}$ under which we have $\ket{\Phi^+}\bra{\Phi^+}$ and over which we have $\ket{\Phi^-}\bra{\Phi^-}$. We examined this effect for both the $p_0=1/2$- and $p_0=1$-optimized vacuum amplitudes.
The $f_{-}$-threshold appears to depend on the depolarizing probability and vacuum amplitudes. For example, the threshold at $p=1/2$ is $f_{-} \approx 0.75$ for $p_0=1/2$-optimized vacuum amplitudes, but $f_{-}\approx 0.643$ for the $p_0=1$-optimized vacuum amplitudes. Furthermore, the separation appears to be largest at the $p$ value that the vacuum amplitudes were optimized for, i.e., $p=p_0=1/2$ in Fig.~\ref{fig:05_a} and $p=p_0=1$ in Fig.~\ref{fig:05_b}. 


To investigate the nature of these thresholds, we classified the state using $L_2$-regularized logistic regression with $f_{-}$ and $p$ as features. The models achieved cross-validated accuracies of $0.993$ for the homogeneous $p_0=1/2$-optimized case and $1.000$ for the homogeneous $p_0=1$-optimized case. In the randomized cases shown in Fig.~\ref{fig:04}, logistic regression using $f_{-}$ as the only feature achieved accuracies of $1.0$ for the $p_0=1/2$-optimized case, $0.940$ for the $p_0=1$-optimized case, and $0.946$ when these datasets were combined.

We additionally tested how well the results from the homogeneous experiments transferred to the heterogeneous random correlated-depolarizing parameter scenario. Specifically, we defined a threshold halfway between the separation at $p=1/2$ for the two homogeneous cases. This approach achieved accuracies of $0.974$ in the $p_0=1/2$-optimized case and $0.935$ in the $p_0=1$-optimized case. However, if we chose a threshold in the same manner but at $p=1$, it performed quite poorly. In fact, for the $p_0=1$-optimized case it achieved an accuracy of $0.496$, meaning that it was worse than randomly guessing. This further supports the hypothesis that since uniformly random depolarizing probabilities average to $p=1/2$, the $p=1/2$ threshold especially from the case of $p_0=1/2$-optimized vacuum amplitudes may be sufficient. If true, this could suggest that in practice one would not need to fully characterize the depolarizing channels and, using the $p_0=1/2$-optimized vacuum amplitudes, still generate high-quality Bell pairs with high probability. However, future analytical and numerical work is needed to understand the exact nature of this for other probability distributions, noise models, entangled states, and network configurations.

These results indicate that, for the correlated depolarizing noise model considered here, repeated stages of spatial-superposition forwarding produce high-quality Bell pairs after only a modest number of hops. They also demonstrate that knowing the control measurement record is sufficient to identify the Bell frame with high accuracy under the tested homogeneous and randomly heterogeneous channel configurations. These results not only support the behaviors expected from Props.~\ref{prop:1} and~\ref{prop:2}, but also suggest that they could be robust under more general conditions. 

\section{Outlook and Concluding Perspectives}
\label{sec:05}

This paper introduced spatial-superposition forwarding as a flexible data-plane primitive for entanglement routing over capability-constrained routes. The primitive is not proposed as a replacement for repeater-based forwarding. Rather, it complements it by introducing an additional route-implementation mode for cases in which elementary-entanglement provisioning or entanglement-connection operations are unavailable, limited, or not scheduled along parts of the selected route. Depending on service requirements, network conditions, and control-plane policies, repeater-based forwarding and spatial-superposition forwarding may therefore be used separately or combined along the same selected route.

Analytically, we showed that the proposed fixed vacuum-amplitude design can drive an initially separable state toward a routed maximally entangled state as the number of forwarding stages increases, both for the all-plus control-measurement record and for a balanced record. Numerically, using Q2NS, we showed that the same fixed-design primitive remains effective beyond the homogeneous analytical setting: high Bell fidelity and concurrence are obtained without post-selecting the control-measurement outcomes, and robustness persists under randomly heterogeneous per-stage values of the correlated-depolarizing parameter. We also showed that the final Bell frame can be inferred from the classical control-measurement record.

The main consequence is that the quality of the delivered quantum resource depends not only on which route is selected, but also on how that route is implemented at the data plane. This is particularly relevant for heterogeneous quantum networks, where operational capabilities are not uniformly available across all nodes and segments. In a repeater-based model, a topologically valid route may become operationally constrained if some nodes or segments cannot support elementary-pair generation, swapping, purification, or other repeater operations required by the selected service. The spatial-superposition model analyzed here changes this interpretation: such segments are not necessarily discarded as unavailable resources, but can be incorporated into a coherent forwarding transformation. Additional spatial-superposition stages can improve the Bell-state fidelity of the routed resource, rather than only degrade it. Thus, the data plane is no longer passive. It can actively participate in generating and refining the entangled resource induced by the selected route.

A first implication is that future entanglement-routing metrics should not rank candidate paths only according to conventional link-level quantities. They should also account for the forwarding semantics used to implement the route. In a forwarding-aware metric, a candidate route would be evaluated according to the quality of the output state induced by the selected forwarding mode, including Bell-state fidelity, concurrence, success probability, resource consumption, and Bell-frame identifiability. In this sense, the number of spatial-superposition stages becomes a route-implementation degree of freedom available to the control plane. Depending on service requirements and operational policies, the control plane may select not only a path, but also the forwarding mode, the number of stages, and the vacuum-amplitude design used to implement that path.

This also opens a broader design space for service-adaptive forwarding. In this paper, we studied a fixed-design instance in which the vacuum amplitudes are selected once according to a nominal design point and then kept fixed across the forwarding stages. This choice is motivated by feasibility: it does not require the physical setup to be re-optimized at every stage according to the actual channel parameter. More generally, however, the vacuum amplitudes themselves can be regarded as forwarding-design parameters. Their selection may depend jointly on the expected noise regime, on the number of required stages, on the operational capabilities along the route, and on the target service. This suggests a future control-plane problem in which routing, forwarding-mode selection, stage allocation, and vacuum-amplitude configuration are optimized jointly.

As discussed in Sec.~\ref{sec:03}, endpoint entanglement sharing is only one state-placement specialization of the same route-mediated forwarding transformation. This broader interpretation suggests that the primitive can be used not only to distribute entanglement, but also to generate, refine or forward, entangled resources for subsequent network operations.

A further direction concerns loop-based resource refinement. If repeated spatial-superposition stages can improve the quality of the routed entangled resource, then closed routes or repeated uses of the same segment may become useful physical operations rather than routing artifacts. A state could be deliberately circulated through a loop, or through a coherent superposition of loops, before delivery, so as to refine the generated entangled resource. This suggests a possible loop-induced purification primitive, in which route structure itself contributes to resource improvement. Whether such a mechanism provides an advantage over conventional purification, and under which loss budgets, memory constraints, and noise models, remains an open problem.

Taken together, these results show that spatial-superposition forwarding can turn route implementation itself into an entanglement-generating and entanglement-refining operation. The broader implication is that routing and forwarding should not be treated as independent design layers in future quantum networks: the quality of the delivered quantum resource depends on the forwarding semantics used to implement the selected route. Designing forwarding-aware routing metrics, service-adaptive forwarding policies, and loop-based refinement primitives are therefore the natural next steps opened by this work.
\begin{appendices}
\section{Proof of proposition 1 and proposition 2}
\label{Appendix_A}
Starting from a 2-qubit state $\rho$, the state resulting from a superposition of two identical correlated depolarizing channels $\mathcal{P}(\cdot)$, after the measurement of the control qubit, is:
\begin{equation}
\label{eq:11}
    \rho'=N(a\rho+b XX\rho+c\rho XX+d XX \rho XX),
\end{equation}
where $a=k_1\pm k_2$, $b=\pm k_3$, $c=\pm k_4$, $d=k_5\pm k_6$, with
\begin{align}
    &k_1=2-\frac{4}{3}p\label{eq:12}\\
    &k_2=(\alpha^*_0\beta_0+\alpha_0\beta^*_0)(1-p)+(\alpha^*_3\beta_3+\alpha_3\beta^*_3)\frac{p}{3}+\nonumber\\
    &+(\alpha^*_3\beta_0+\alpha_0\beta^*_3)\sqrt{\frac{p(1-p)}{3}}+(\alpha^*_0\beta_3+\alpha_3\beta^*_0)\sqrt{\frac{p(1-p)}{3}},\label{eq:13}\\
    &k_3=(\alpha^*_1\beta_3+\alpha_3\beta^*_1)\frac{p}{3}-(\alpha^*_2\beta_3+\alpha_3\beta^*_2)\frac{p}{3}+\nonumber\\
    &+(\alpha^*_1\beta_0+\alpha_0\beta^*_1)\sqrt{\frac{p(1-p)}{3}}-(\alpha^*_2\beta_0+\alpha_0\beta^*_2)\sqrt{\frac{p(1-p)}{3}},\label{eq:14}
\end{align}
\begin{align}
    &k_4=(\alpha^*_3\beta_1+\alpha_1\beta^*_3)\frac{p}{3}-(\alpha^*_3\beta_2+\alpha_2\beta^*_3)\frac{p}{3}+\nonumber\\
    &+(\alpha^*_0\beta_1+\alpha_1\beta^*_0)\sqrt{\frac{p(1-p)}{3}}-(\alpha^*_0\beta_2+\alpha_2\beta^*_0)\sqrt{\frac{p(1-p)}{3}},\label{eq:15}\\
    &k_5=\frac{4}{3}p\label{eq:16}\\
    &k_6=(\alpha^*_1\beta_1+\alpha_1\beta^*_1)\frac{p}{3}-(\alpha^*_1\beta_2+\alpha_2\beta^*_1)\frac{p}{3}-\nonumber\\
    &-(\alpha^*_2\beta_1+\alpha_1\beta^*_2)\frac{p}{3}+(\alpha^*_2\beta_2+\alpha_2\beta^*_2)\frac{p}{3},\label{eq:17}
\end{align}
and $N=1/(a+d+(b+c)Tr[XX\rho])$ is the normalization constant.
If the initial state is $\rho=\ket{00}\bra{00}$ then the state after one forwarding stage has the form
\begin{equation}
\label{eq:18}
    \rho'=N(a\ket{00}\bra{00}+b \ket{11}\bra{00}+c\ket{00}\bra{11}+d \ket{11}\bra{11}),
\end{equation}
where $N=1/(a+d)$.

The $+$($-$) sign in the coefficients corresponds to the fact that the control qubit is measured in the state $\ket{+}\bra{+}$($\ket{-}\bra{-}$) with probability $p_{\pm}$=1/(4N).
Given the generic form of a state after the superposition of two depolarizing channels it is easy to see that iteratively applying this map the state will maintain this form. In particular, defining
\begin{align}
    &a_n=\frac{1}{4}\sum_{\mu,\nu=\{-1,1\}}\Lambda^{(n)}_{\mu\nu},\;b_n=\frac{1}{4}\sum_{\mu,\nu=\{-1,1\}}\mu\Lambda^{(n)}_{\mu\nu}\,\label{eq:19}\\
    &c_n=\frac{1}{4}\sum_{\mu,\nu=\{-1,1\}}\nu\Lambda^{(n)}_{\mu\nu}, \;d_n=\frac{1}{4}\sum_{\mu,\nu=\{-1,1\}}\mu\nu\Lambda^{(n)}_{\mu\nu},\label{eq:20}
\end{align}
where $\Lambda^{(n)}_{\mu\nu}$ is defined as 
\begin{equation}
\label{eq:21}
    \Lambda^{(n)}_{\mu\nu}=\prod^n_{j=1}\lambda_{\mu\nu}(s_j),
\end{equation}
with $s_j\in\{-1,1\}$ and $\lambda_{\mu\nu}(s_j)=(k_1+s_j k_2)+\mu s_j k_3+\nu s_j k_4+\mu\nu  (k_5+s_j k_6)$, then the generic state after $n$ forwarding stages has the form
\begin{align}
\label{eq:22}
    &\rho^n=N_n(a_n\ket{00}\bra{00}+b_n \ket{11}\bra{00}+\nonumber\\
    &+c_n\ket{00}\bra{11}+d_n \ket{11}\bra{11}),
\end{align}
where the $n$-th stage normalization constant is $N_n=1/(a_n+d_n)$. It is important to notice that the probability of the outcomes of the control qubit measurement is not constant and at the $n$-th stage the probability is $p_\pm=N_{n-1}/(4N_n)$.

In order to evaluate the establishment of the entanglement, the best strategy is to evaluate the fidelity between this state and the Bell state $\rho_{\ket{\Phi^{\pm}}} =\ket{\Phi^\pm}\bra{\Phi^\pm}$. The fidelity is evaluated as $F\eqdef \mathrm{Tr}\!\left[\sqrt{\sqrt{\rho^n}\,\rho_{\ket{\Phi^\pm}}\,\sqrt{\rho^n}}\right]$. Using this definition and the expression for the state of~\cref{eq:22}, the Fidelity is 

\begin{figure*}[t!]
\begin{equation}
\label{eq:26}
    F_{\ket{\Phi^+}}=\sqrt{\frac{1}{1 + 9^n (3 -4 (1 - p) p - 4 \sqrt{(1- p) p})^{(n/2)} ((27 - 8 p - 6 \sqrt{(1 - p) p}) (9 + 8 p + 6 \sqrt{(1 - p) p}))^{(-n/2)}}}
\end{equation}
\end{figure*}

\begin{equation}
\label{eq:23}
    F_{\Phi^\pm}=\sqrt{\frac{N_n(a_n\pm b_n\pm c_n+ d_n)}{2}},
\end{equation}
which using the expressions of $\Lambda^{(n)}_{\mu\nu}$ can be written respectively as 
\begin{align}
\label{eq:24}
    &F_{\Phi^+}=\sqrt{\frac{\lambda^{n_+}_{11}(1)\lambda^{n_-}_{11}(-1)}{\lambda^{n_+}_{11}(1)\lambda^{n_-}_{11}(-1)+\lambda^{n_+}_{-1,-1}(1)\lambda^{n_-}_{-1,-1}(-1)}}\\
\label{eq:25}
    &F_{\Phi^-}=\sqrt{\frac{\lambda^{n_+}_{-1,-1}(1)\lambda^{n_-}_{-1,-1}(-1)}{\lambda^{n_+}_{11}(1)\lambda^{n_-}_{11}(-1)+\lambda^{n_+}_{-1,-1}(1)\lambda^{n_-}_{-1,-1}(-1)}},
\end{align}

where $n_\pm$ represent the number of stages in which the control qubit is found in $\ket{\pm}\bra{\pm}$.
Focusing on the case in which the control qubit is always measured in $\ket{+}\bra{+}$ state, the coefficients assume the form
\begin{align}
    &a_n=\frac{1}{4}(\lambda^n_1+\lambda^n_2+\lambda^n_3+\lambda^n_4), \; b_n=\frac{1}{4}(\lambda^n_1+\lambda^n_2-\lambda^n_3-\lambda^n_4),\label{eq:27}\\
    &c_n=\frac{1}{4}(\lambda^n_1-\lambda^n_2+\lambda^n_3-\lambda^n_4),\;d_n=\frac{1}{4}(\lambda^n_1-\lambda^n_2-\lambda^n_3+\lambda^n_4),\label{eq:28}
\end{align}
with
\begin{align}
    &\lambda_1=a+b+c+d,\;\lambda_2=a+b-c-d,\label{eq:29}\\
    &\lambda_3=a-b+c-d,\;\lambda_4=a-b-c+d.\label{eq:30}
\end{align}

This expression can be proven by induction. In fact, the formula holds for $n=1$ and, assuming that it is true for $n$, it is easy to see that for $n+1$ the expression becomes
\begin{align}
\label{eq:31}
    \rho^{(n+1)}&=\frac{N_{(n+1)}}{N_{(n)}}(a\rho^n+b XX\rho^n+c\rho^n XX+d XX \rho^n XX)\nonumber\\
    &=N_{(n+1)}(a_{(n+1)}\ket{00}\bra{00}+b_{(n+1)} \ket{11}\bra{00}+\nonumber\\
    &+c_{(n+1)}\ket{00}\bra{11}+d_{(n+1)} \ket{11}\bra{11}).
\end{align}

Imposing the vacuum amplitudes values as \begin{equation}\label{eq:32}
    \alpha_0=-\beta_0=-\frac{1}{\sqrt{2}}, \,
    \alpha_1=-\alpha_2=-\alpha_3, \,
    \beta_1=-\beta_2=-\beta_3,
  \end{equation}
with $\alpha_1=\beta_2=1/\sqrt{6}$,
the fidelity with respect to the $\ket{\Phi^+}\bra{\Phi^+}$ state has value
\begin{equation}
\label{eq:33}
    F_{\ket{\Phi^+}}=\sqrt{\frac{1}{1+\frac{(9-18\sqrt{(1-p)p})^n}{(9+8p+6\sqrt{p(1-p)})^n}}}.
\end{equation}

If $p=0$ the fidelity has a constant value of $1/\sqrt{2}$ for every value of $n$, if $p\neq0$ the limit for large n is
\begin{equation}
\label{eq:34}
    \lim_{n\rightarrow+\infty}\sqrt{\frac{1}{1+\frac{(9-18\sqrt{(1-p)p})^n}{(9+8p+6\sqrt{p(1-p)})^n}}}=1.
\end{equation}

Therefore, as the number of forwarding stages increases, the Bell-state fidelity approaches unity for every $p\neq 0$, proving Prop.~\ref{prop:1}. If one applies the same substitutions in the case in which half of the time the control qubit is measured in $\ket{+}\bra{+}$ state, i.e., $n_+=n_-=n/2$ one can find~\cref{eq:26}

If, again, one takes the limit of this expression for $n\rightarrow+\infty$, the same values are found, i.e. $1/\sqrt{2}$ for $p=0$ and $1$ otherwise and that proves Prop.~\ref{prop:2}.

\end{appendices}

\bibliographystyle{IEEEtran}
\bibliography{Bibliography.bib}

\end{document}

%% file: figures/tikz/protocol_comparison.tex
\definecolor{darkgray}{HTML}{333333}
\definecolor{orange}{HTML}{C68A3D}
\definecolor{skyblue}{HTML}{5D7A96}
\definecolor{rose}{HTML}{B5707A}
\definecolor{capgood}{HTML}{6E8F71}

\tikzset{
    route/.style={line width=0.95pt, draw=black},
    faintlink/.style={line width=0.35pt, draw=darkgray!35},
    outerpanel/.style={
        draw=darkgray,
        line width=0.85pt,
        rounded corners=2mm,
        inner sep=5pt
    },
    controlpanel/.style={outerpanel, fill=black!3},
    datapanel/.style={outerpanel, fill=black!3},
    conventionalpanel/.style={outerpanel, fill=black!3},
    proposedpanel/.style={outerpanel, fill=black!3},
    dashedframe/.style={
        draw=darkgray!35,
        dashed,
        line width=0.65pt,
        rounded corners=2mm,
        inner sep=5pt
    },
    legendframe/.style={
        draw=black,
        line width=0.6pt,
        rounded corners=0.5mm,
        inner sep=2pt
    },
    qnode/.style={
        circle,
        draw=darkgray,
        line width=0.75pt,
        fill=black!10,
        minimum size=5.5mm,
        inner sep=0pt,
        font=\bfseries
    },
    routenode/.style={
        circle,
        draw=darkgray,
        line width=0.6pt,
        fill=black!7,
        minimum size=6.9mm,
        inner sep=0pt,
        font=\scriptsize\bfseries
    },
    backgroundnode/.style={
        circle,
        draw=darkgray!40,
        line width=0.5pt,
        fill=black!4,
        minimum size=6.3mm,
        inner sep=0pt
    },
    paneltitle/.style={font=\bfseries, align=center},
    tinylabel/.style={font=\footnotesize, align=center},
    smalllabel/.style={font=\footnotesize, align=center},
    statebox/.style={
        draw=darkgray,
        line width=0.6pt,
        rounded corners=1mm,
        fill=white,
        minimum height=5mm,
        inner sep=1.5pt,
        font=\scriptsize
    },
    branchK/.style={line width=0.8pt, draw=orange},
    branchJ/.style={line width=0.8pt, draw=skyblue},
    opboxK/.style={
        draw=darkgray,
        line width=0.55pt,
        fill=orange!76,
        minimum width=4.2mm,
        minimum height=4.2mm,
        inner sep=0pt,
        font=\scriptsize\bfseries
    },
    opboxJ/.style={
        draw=darkgray,
        line width=0.55pt,
        fill=skyblue!82,
        minimum width=4.2mm,
        minimum height=4.2mm,
        inner sep=0pt,
        font=\scriptsize\bfseries
    },
    classical/.style={->, line width=0.5pt, dashed, draw=darkgray},
    qubitmini/.style={
        circle,
        draw=darkgray,
        line width=0.55pt,
        fill=rose!78,
        minimum size=3.0mm,
        inner sep=0pt
    },
    qubitminifaded/.style={
        circle,
        draw=darkgray!55,
        line width=0.5pt,
        fill=darkgray!22,
        minimum size=2.8mm,
        inner sep=0pt
    },
    entwave/.style={
        line width=0.7pt,
        draw=rose,
        decorate,
        decoration={snake, amplitude=0.46mm, segment length=2.3mm}
    },
    leadernote/.style={
        font=\scriptsize\itshape,
        text=darkgray,
        align=left
    }
}

\newcommand{\bsmglyph}{%
\begin{tikzpicture}[x=1mm,y=1mm,baseline=-0.5ex]
    \node[qubitmini] (a) at (1.5,8.8) {};
    \node[qubitmini] (b) at (5.9,8.8) {};
    \node[qubitmini] (c) at (12.1,8.8) {};
    \node[qubitmini] (d) at (16.5,8.8) {};
    \draw[entwave] (a) -- (b);
    \draw[entwave] (c) -- (d);

    \draw[thick,dashed,rounded corners=0.8mm]
        (4.35,6.65) rectangle (13.65,10.55);
    \node[font=\footnotesize\bfseries, fill=white, inner xsep=1pt]
        at (9.0,12.28) {BSM};

    \draw[semithick,-Latex] (9.0,6.65) -- (9.0,3);

    \node[qubitmini]      (a2) at (1.5,1) {};
    \node[qubitmini]      (d2) at (16.5,1) {};
    \node[qubitminifaded] (b2) at (6.0,2.5) {};
    \node[qubitminifaded] (c2) at (12.0,2.5) {};
    \draw[entwave]
        (a2) to[out=-18,in=-162,looseness=1.18] (d2);
\end{tikzpicture}%
}

\newcommand{\plainmeter}{%
\begin{tikzpicture}[x=1mm,y=1mm,baseline=-0.5ex]
    \draw[
        semithick,
        rounded corners=0.55mm,
        fill=black!8,
        draw=darkgray
    ] (0,0) rectangle (4.8,4.4);

    \draw[semithick] (1.0,1.95) arc[start angle=180,end angle=0,radius=1.2mm];

    \node[font=\tiny] at (1.0, 1.15) {\textbf{+}};
    \node[font=\footnotesize] at (3.4, 0.9) {-};

    \draw[semithick] (2.2,1.95) -- ++(0.5,1.6);
\end{tikzpicture}%
}

\newcommand{\capAvailable}{%
\begin{tikzpicture}[x=1mm,y=1mm,baseline=-0.4ex]
    \draw[draw=capgood, line width=0.7pt] (2.5,2.5) circle (2.2mm);
    \draw[draw=capgood, line width=0.85pt, line cap=round, line join=round]
        (1.3,2.5) -- (2.15,1.55) -- (3.75,3.35);
\end{tikzpicture}%
}

\newcommand{\capUnavailable}{%
\begin{tikzpicture}[x=1mm,y=1mm,baseline=-0.4ex]
    \draw[draw=rose, line width=0.7pt] (2.5,2.5) circle (2.2mm);
    \draw[draw=rose, line width=0.85pt, line cap=round] (1.35,1.35) -- (3.65,3.65);
    \draw[draw=rose, line width=0.85pt, line cap=round] (1.35,3.65) -- (3.65,1.35);
\end{tikzpicture}%
}

\begin{tikzpicture}[
    >=Latex,
    font=\small,
    line cap=round,
    line join=round,
    every node/.style={text=darkgray}
]

\node[
    dashedframe,
    minimum width=4.5cm,
    minimum height=5.20cm,
    anchor=north west
] (control) at (0,4.95) {};

\node[
    paneltitle,
    anchor=north,
    text width=4.2cm
] at ($(control.north)+(0,-0.15)$)
{\textbf{CONTROL PLANE}\\[-0.2ex]{\scriptsize (forwarding-aware route selection)}};

\begin{scope}[shift={(0.528,1.742)}]
\begin{scope}[scale=0.82, transform shape]
\node[qnode]      (gs) at (0.00,0.10) {$s$};
\node[routenode]  (g1) at (1.05,0.40) {$r_1$};
\node[routenode]  (g2) at (2.10,-0.05) {$r_2$};
\node[routenode]  (g3) at (3.15,0.35) {$r_3$};
\node[qnode]      (gd) at (4.20,0.05) {$d$};

\node[backgroundnode] (u1) at (0.30,1.30) {};
\node[backgroundnode] (u2) at (2.10,1.50) {};
\node[backgroundnode] (u3) at (3.90,1.30) {};
\node[backgroundnode] (l1) at (0.85,-1.10) {};
\node[backgroundnode] (l2) at (2.10,-1.30) {};
\node[backgroundnode] (l3) at (3.55,-1.10) {};

\draw[faintlink] (gs) -- (u1) -- (u2) -- (u3) -- (gd);
\draw[faintlink] (gs) -- (l1) -- (l2) -- (l3) -- (gd);
\draw[faintlink] (u1) -- (g1);
\draw[faintlink] (u2) -- (g2);
\draw[faintlink] (u3) -- (g3);
\draw[faintlink] (l1) -- (g1);
\draw[faintlink] (l2) -- (g2);
\draw[faintlink] (l3) -- (g3);

\draw[route] (gs) -- (g1) -- (g2) -- (g3) -- (gd);

\node[inner sep=0.3mm, scale=0.85] at (0.55,-0.05) {\capAvailable};
\node[inner sep=0.3mm, scale=0.85] at (1.45,-0.15) {\capUnavailable};
\node[inner sep=0.3mm, scale=0.85] at (2.725,-0.15) {\capUnavailable};
\node[inner sep=0.3mm, scale=0.85] at (3.675,-0.20) {\capAvailable};
\end{scope}
\end{scope}

\draw[->, line width=0.9pt, draw=black]
    (4.5,0.95) -- (4.90,0.95);

\node[
    datapanel,
    minimum width=12.20cm,
    minimum height=8.5cm,
    anchor=north west
] (data) at (4.90,4.95) {};

\node[
    paneltitle,
    anchor=north,
    text width=13.6cm
] at ($(data.north)+(0,-0.15)$)
{\textbf{DATA-PLANE IMPLEMENTATION}\\[-0.2ex]{\scriptsize(capability-aware generalized forwarding realization)}};

\node[
    conventionalpanel,
    minimum width=11.55cm,
    minimum height=3.0cm,
    anchor=north west
] (conv) at (5.20,3.80) {};

\node[
    paneltitle,
    anchor=north
] (titleA) at ($(conv.north)+(0,-0.05)$)
{(a) Repeater-only route realization};

\begin{scope}[shift={(-0.65,0.48)}]
\node[qnode] (cs)  at (6.45,2.30) {$s$};
\node[qnode] (cr1) at (9.05,2.30) {$r_1$};
\node[qnode] (cr2) at (11.65,2.30) {$r_2$};
\node[qnode] (cr3) at (14.25,2.30) {$r_3$};
\node[qnode] (cd)  at (16.85,2.30) {$d$};

\node[qubitmini] (p1a) at (7.15,2.30) {};
\node[qubitmini] (p1b) at (8.35,2.30) {};
\draw[entwave] (p1a) -- (p1b);

\node[scale=1] at (10.35,2.33) {\capUnavailable};

\node[qubitmini] (p4a) at (14.95,2.30) {};
\node[qubitmini] (p4b) at (16.15,2.30) {};
\draw[entwave] (p4a) -- (p4b);

\node[scale=1] at (12.95,2.33) {\capUnavailable};

\node[inner sep=0pt, scale=0.72] (sw1) at (9.05,1.20) {\bsmglyph};
\node[inner sep=0pt, scale=0.72] (sw3) at (14.25,1.20) {\bsmglyph};

\draw[classical] (cr1.south) -- ($(sw1.north)+(0,0.05)$);
\draw[classical] (cr3.south) -- ($(sw3.north)+(0,0.05)$);
\end{scope}

\node[
    font=\bfseries\scriptsize,
    text=rose,
    anchor=south
] at ($(conv.south)+(0,0.9)$)
{(service may be unsupported)};

\node[
    proposedpanel,
    minimum width=11.55cm,
    minimum height=3.75cm,
    anchor=north west
] (prop) at (5.20,0.5) {};

\node[
    paneltitle,
    anchor=north
] (titleB) at ($(prop.north)+(0,-0.18)$)
{(b) Capability-aware hybrid route realization};

\begin{scope}[shift={(-0.65,1.35)}]
\node[qnode] (bs)  at (6.45,-2.65) {$s$};
\node[qnode] (br1) at (9.05,-2.65) {$r_1$};
\node[qnode] (br2) at (11.65,-2.65) {$r_2$};
\node[qnode] (br3) at (14.25,-2.65) {$r_3$};
\node[qnode] (bd)  at (16.85,-2.65) {$d$};

\node[qubitmini] (q1a) at (7.15,-2.65) {};
\node[qubitmini] (q1b) at (8.35,-2.65) {};
\draw[entwave] (q1a) -- (q1b);


\draw[draw=darkgray, line width=0.65pt]
    (9.35,-3.28) rectangle (11.3,-1.8);

\shade[
    top color=orange!82,
    bottom color=skyblue!82,
    draw=darkgray,
    thin
] (9.45,-2.81) rectangle (9.65,-2.49);

\draw[branchK, line width=0.9pt, -Latex]
    (9.66,-2.54) to[out=45,in=135] (11.30,-2.54);
\draw[branchJ, line width=0.9pt, -Latex]
    (9.66,-2.57) to[out=-45,in=-135] (11.30,-2.57);

\node[opboxK] at (10.48,-2.22) {$\mathcal K_1$};
\node[opboxJ] at (10.48,-2.90) {$\mathcal J_1$};

\node[inner sep=0pt, scale=1.05] (meter1) at (11.65,-3.75) {\plainmeter};
\draw[classical] (br2.south) -- ($(meter1.north)+(0,0.05)$);

\draw[draw=darkgray, line width=0.65pt]
    (11.95,-3.28) rectangle (13.9,-1.8);

\shade[
    top color=orange!82,
    bottom color=skyblue!82,
    draw=darkgray,
    thin
] (12.05,-2.81) rectangle (12.25,-2.49);

\draw[branchK, line width=0.9pt, -Latex]
    (12.26,-2.54) to[out=45,in=135] (13.90,-2.54);
\draw[branchJ, line width=0.9pt, -Latex]
    (12.26,-2.57) to[out=-45,in=-135] (13.90,-2.57);

\node[opboxK] at (13.08,-2.22) {$\mathcal K_2$};
\node[opboxJ] at (13.08,-2.90) {$\mathcal J_2$};

\node[inner sep=0pt, scale=1.05] (meter2) at (14.25,-3.75) {\plainmeter};
\draw[classical] (br3.south) -- ($(meter2.north)+(0,0.05)$);

\node[qubitmini] (q4a) at (14.95,-2.65) {};
\node[qubitmini] (q4b) at (16.15,-2.65) {};
\draw[entwave] (q4a) -- (q4b);
\end{scope}

\node[
    font=\bfseries\scriptsize,
    text=capgood,
    anchor=south
] at ($(prop.south)+(0,0.15)$)
{(service may be supported)};

\draw[legendframe] (0,-0.55) rectangle (4.50,-2.15);

\node[tinylabel, anchor=north, text width=4.10cm, align=center] (routecaption) at (2.25,-0.60)
{selected route: $s \rightarrow r_1 \rightarrow r_2 \rightarrow r_3 \rightarrow d$};

\node[scale=0.65] at (0.45,-1.55) {\capAvailable};
\node[font=\scriptsize, anchor=west] at (0.78,-1.55) {repeater capabilities available};

\node[scale=0.65] at (0.45,-1.90) {\capUnavailable};
\node[font=\scriptsize, anchor=west] at (0.78,-1.90) {repeater capabilities unavailable};

\end{tikzpicture}